\documentclass[journal]{IEEEtran}
\usepackage[utf8]{inputenc}
\usepackage{graphicx}
\usepackage{amsmath}
\usepackage{amsfonts}
\usepackage{amssymb}
\usepackage[hidelinks]{hyperref}
\usepackage{cite}
\usepackage[noabbrev]{cleveref}
\usepackage{siunitx}
\usepackage{booktabs}
\usepackage{todonotes}

\def\equationautorefname~#1\null{%
	(#1)}

\graphicspath{{./fig/}}

\author{
	Carlos J. Ramos-Salas$^{*}$, Alejandro Mu\~noz Manterola, Noelia Naranjo, 
	Alberto Gasc\'on Bravo, Luis M. D\'iaz Angulo and Valent\'in de la Rubia 
	\thanks{C.~J.~Ramos-Salas, A.~Mu\~noz Manterola, A.~Gasc\'on Bravo, and L.~M.~D\'iaz Angulo are with the Department of Electromagnetism and State Matter Physics, Universidad de Granada, 18003 Granada, Spain. N. Naranjo and V.~de~la~Rubia are with the Departamento de Matem\'atica Aplicada a las TIC, ETSI de Telecomunicaci\'on, Universidad Polit\'ecnica de Madrid, 28040 Madrid, Spain. Corresponding author: C.~J.~Ramos-Salas (e-mail: cramoss@ugr.es).}
}
\date{\today}
\title{Multi-Angle Radar Cross Section Characterization via Model Order Reduction with the Discontinuous Galerkin Time-Domain Method}

\begin{document}
	\maketitle
	
	\begin{abstract}
		Computing the radar cross section (RCS) of a complex target over many incidence angles is costly, since each incidence angle may require a full-wave simulation. 
		This paper presents a low-dimensional characterization of the target, built with snapshot-based model order reduction (MOR) of discontinuous Galerkin time-domain (DGTD) Maxwell scattering simulations. 
		Snapshots from full-order simulations at several incidence directions define a proper orthogonal decomposition (POD) basis, onto which the full-order system is projected to obtain a reduced-order model, to be advanced in time with the same time step as the full-order one. 
		The reduced time-domain responses are projected back to the full-dimensional space, where they can be transformed to the frequency domain to obtain broadband RCS. 
		We validate the approach on a two-dimensional perfectly electrically conducting scatterer with non-trivial geometry and on a three-dimensional National Aeronautics and Space Administration (NASA) almond, each tested against full-order DGTD results. 
		The full-order models, with $N=316{,}920$ and $N=5{,}619{,}180$ unknowns, are reduced to ranks $r=727$ and $r=246$ (state-dimension reduction of about $436$ and $2.3\times10^{4}$).
		The reduced models reproduce the full-order RCS when the training incidences lie close to the angle under test.
		On the two-dimensional scatterer, training gaps of $5^\circ$ and $10^\circ$ leave a departure from the full-order pattern at the upper end of the band.
		One uniform mesh refinement does not remove that departure.
		Halving those offsets restores agreement, so that a reusable reduced-order characterization of the target can support multi-angle scattering analysis.
	\end{abstract}
	
	\begin{IEEEkeywords}
		discontinuous Galerkin methods,
		model order reduction,
		proper orthogonal decomposition,
		radar cross section,
		time-domain analysis,
		computational electromagnetics
	\end{IEEEkeywords}
	
	\section{Introduction}\label{sec:introduction}

\IEEEPARstart{R}{adar} cross section (RCS) analysis aims to quantify the electromagnetic scattering response of an object and is a key measure of its detectability which depends on an object's geometry, material properties, and the incidence angle of the incoming wave~\cite{Skolnik1962,RCS_6g}.
Predicting it over a range of angles of incidence and scattering is important in radar-system design, target detection, and stealth applications. 
In particular, analysis involving multiple angles of incidence is computationally demanding for complex targets, such as vehicles and aircraft~\cite{RCS_bouncingRays}, because it may require a full-scale simulation at each incidence angle of interest.

Several strategies have been proposed to reduce this computational cost. 
For perfectly electrically conducting (PEC) targets, one possible approach consists of exploiting the angular stability of surface illumination~\cite{PEC_multiangle_RCS}.
In monostatic analysis, other methods use the strong correlation between adjacent incidence angles to generate an initial guess closer to the converged solution~\cite{initialGuess_RCS_Gao, initialGuess_RCS_Dong}. 
The cost of solving the resulting systems can also be reduced using preconditioners, including incomplete lower--upper (LU) decomposition~\cite{ILU_preconditioning} and sparse approximate inverse preconditioning~\cite{Sparse_inverse_preconditioning}.

A complementary strategy is model order reduction (MOR)~\cite{Benner_MOR_V2,morBenGW15,de2009reliable,Xihao_2014}. 
MOR constructs an ad hoc low-dimensional representation of the full-order model (FOM) as a function of physical parameters, while still retaining its dominant behavior, thereby reducing the cost of repeated simulations.
A widely used approach for constructing a reduced-order model (ROM) is proper orthogonal decomposition (POD), which extracts the dominant modes from a set of snapshots and uses them to form a basis for projecting the FOM onto a low-dimensional subspace \cite{nicolini2019model,POD_2,xue2020rapid}. 
A central challenge in snapshot-based MOR is ensuring that the snapshot ensemble represents the system's dynamics over the operating conditions of interest~\cite{chellappa2023infsup,Alla_posteriori_snapshot,automated_ROM_selection}. 
For multi-incidence scattering, this means constructing a reduced basis that captures the response over the incidence angles to be analyzed. 
Multi-incidence training addresses this challenge by assembling snapshots from FOM simulations at multiple incidence directions. 
The resulting basis is therefore informed by responses across the angular range of interest, while the required number of training incidences depends on the target's size and complexity and on the angular range to be modeled~\cite{Lee2023, delaRubia2018CRBM, Nilsson2005, Pan2014}.
Once constructed, the ROM enables interpolation to new incidence directions not included in the training set, taking advantage of the existing correlation between adjacent angles, making it possible to conduct parametric studies on the same geometry without additional full-order simulations \cite{MonjedelaRubia2020EFIE, NoeliaRCSarXiv2026}. 

Previous studies have combined the discontinuous Galerkin time-domain (DGTD) method and MOR, demonstrating their potential for efficient and accurate simulation~\cite{zhu2024_dg_pod,yu2024_maxwell_mor,zhao2021_em_gpr}. 
DGTD is well suited to this framework because it accommodates complex geometries, uses explicit time-stepping that can be formulated in state-space form, and supports accurate broadband and antenna simulations~\cite{alvarez2015, bao2019}. 
Building on this, we apply multi-incidence, snapshot-based MOR to electromagnetic scattering simulated with DGTD~\cite{MunozManterola2026DGTD}. 
In this work, snapshots from a set of full-order simulations are used to build a reduced-dimension characterization of the target, which allows time-domain scattering problems to be studied in the reduced space. 
The main distinction from the previous work in~\cite{NoeliaRCSarXiv2026} lies in the domain used to construct the reduced model.
That work uses frequency-domain method-of-moments surface-current solutions at selected incidence angles for monostatic angular sweeps, whereas the present approach uses time-domain DGTD snapshots.
The reduced time-domain response can then be projected back to the full-dimensional space and transformed to obtain RCS at multiple frequencies within the excitation bandwidth.

We evaluate the approach on two benchmarks: (1)~a two-dimensional PEC scatterer with non-trivial geometry, trained using four incidence angles from a single FOM run and tested at a held-out angle; and (2)~a three-dimensional National Aeronautics and Space Administration (NASA) almond, trained using an eight-angle incidence set and tested with a front-incident planewave. 
For each case, we report the FOM size ($N = 6 \, n_{\mathrm{dofs}}$), sparsity, reduced rank ($r$) and state-dimension reduction ratio.
The ROMs reproduce the FOM RCS predictions at modest rank.
For the two-dimensional scatterer, agreement at the held-out angle depends on the angular spacing of the training incidences.

The remainder of the paper is organized as follows. 
The DGTD discretization in state-space form, the POD-based Galerkin reduction framework, and the multi-incidence training strategy are presented in \autoref{sec:formulation}. 
The results and FOM/ROM statistics for both benchmarks are reported in \autoref{sec:results}, and concluding remarks are given in \autoref{sec:conclusions}.
	\section{Formulation}\label{sec:formulation}
\subsection{DGTD for Maxwell's equations}
Maxwell's curl equations in the time domain for the electric field \(\vec{E}\) and the magnetic field \(\vec{H}\) are given by
\begin{align}
    \mu \partial_t \vec{H} = -\nabla \times \vec{E},\\
    \varepsilon \partial_t \vec{E} = \nabla \times \vec{H},
\end{align}
where $\mu$ is the magnetic permeability and $\varepsilon$ is the electric permittivity of the medium. 
To apply a discontinuous Galerkin (DG) formalism to these equations, we start by tessellating the problem domain into $K$ non-overlapping elements. 
Within each element $k$, the fields are approximated by a set of basis functions and expanded as
\begin{equation}
    u^k(\vec{r}) \approx \sum_{i=1}^{N_p} u^k(\vec{r}_i) \ell_i^k(\vec{r}),
\end{equation}
where $\ell_i^k$ are the $N_p$ Lagrange interpolating polynomials of the $k$-th element, satisfying $\ell_i^k(\vec{r}_j) = \delta_{ij}$. Applying the formalism described in \cite{hesthaven2007}, the evolution of the magnetic field coefficients for the $k$-th element can be expressed as
\begin{align}
    d_t \mathbf{H}_x = \mu^{-1} \bigg(
        &{-}\mathcal{D}_y\,\mathbf{E}_z + \mathcal{D}_z\,\mathbf{E}_y \notag \\
        &+ \mathcal{M}^{-1} \oint_{\partial \hat{\mathsf{D}}} \frac{J^s}{J}\,
        \mathbf{f}^*_{H_x}\,\boldsymbol{\ell}\,ds 
    \bigg),
    \label{eq:Hx-update}
\end{align}
where $\mathbf{H}_x$ denotes the vector of $N_p$ degrees of freedom (DOFs) for $H_x$ on the element, $\mathcal{D}_{y}$ and $\mathcal{D}_{z}$ are the differentiation matrices, $\mathcal{M}$ is the element mass matrix, and $J^s/J$ is the ratio of the surface to volume Jacobian at the boundary nodes.
The numerical flux $\mathbf{f}^*_{H_x}$ is derived from the Rankine--Hugoniot conditions for heterogeneous media,
\begin{align}
    \mathbf{f}^*_{H_x} = \frac{Y^+}{Y^{+}{+}Y^{-}} & \big({-}n_y\,{[\![\mathbf{E}_z]\!]} + n_z\,{[\![\mathbf{E}_y]\!]}\big) \notag \\
    + \frac{\alpha}{Y^{+}{+}Y^{-}} & \big({[\![\mathbf{H}_x]\!]} - n_x\,(\hat{\mathbf{n}} \cdot {[\![\mathbf{H}]\!]})\big),
    \label{eq:flux}
\end{align}
where $Y^{\pm} = \sqrt{\varepsilon^{\pm}/\mu^{\pm}}$ are the wave admittances of the local and neighboring elements, $\hat{\mathbf{n}} = (n_x, n_y, n_z)$ is the outward unit normal, ${[\![u]\!]} = u^- - u^+$ denotes the jump across the interface, and the parameter $\alpha \in [0,1]$ controls the dissipation of the upwind flux scheme.

All the element-wise equations can be collected and expressed as a linear time-invariant system that describes the dynamics of the state vector $\mathbf{q} = [\mathbf{E},\mathbf{H}]$ that stacks all the system's DOFs,
\begin{equation} 
    d_t \, \mathbf{q}(t) = \mathcal{A}\,\mathbf{q}(t) + \mathcal{B}\,\mathbf{u}(\vec{r}, t),
    \label{eq:state_form_dgtd}
\end{equation}
where  $\mathcal{A} = \mathcal{M}_g^{-1}\mathcal{L}$ is the global evolution operator with $\mathcal{M}_g$ the block-diagonal mass matrix and $\mathcal{L}$ the sparse coupling operator, and $\mathcal{B} = \mathcal{M}_g^{-1}\mathcal{L}_{\mathrm{src}}$ is the source injection operator, with $\mathcal{L}_{\mathrm{src}}$ the sparse matrix of upwind-flux integrals restricted to total-field/scattered-field (TFSF) interface faces and $\mathbf{u}(\vec{r}, t)$ the prescribed incident field acting as the exterior state on those faces.
In practice, the finite-element space is scalar of size $n_{\mathrm{dofs}}$ per field component; the six Maxwell unknowns $E_x,E_y,E_z,H_x,H_y,H_z$ are packed by placing their component-wise DG sub-operators into the corresponding block offsets of a single sparse matrix of size $N\times N$ with $N=6\,n_{\mathrm{dofs}}$ (and likewise for the columns when face-neighbor DOFs are present).
Thus $\mathcal{A}$ is not six independent evolution operators, but one monolithic operator obtained by merging those blocks.
The global system is advanced in time by a fourth-order explicit Runge--Kutta scheme~\cite{hesthaven2007}.

\subsection{Model Order Reduction by Proper Orthogonal Decomposition}\label{sec:pod}
POD is a model order reduction approach that extracts the dominant features and modes from a collection of high-dimensional data, so-called snapshots.
The method constructs an orthonormal basis of rank $r$ ($r \ll N$) that captures the most significant behavior, enabling projection of the full system onto a low-dimensional subspace.

Let $\mathbf{Q}$ be the snapshot matrix containing solutions of equation \eqref{eq:state_form_dgtd} at discrete time samples:
\begin{equation}
    \mathbf{Q} = \begin{bmatrix} \mathbf{q}(t_1) & \mathbf{q}(t_2) & \cdots & \mathbf{q}(t_{N_s}) \end{bmatrix}.
    \label{eq:snapshot_matrix}
\end{equation}
POD identifies an orthonormal basis $\mathbf{U}$ of the most energetic modes via singular value decomposition (SVD):
\begin{equation}
    \mathbf{Q} = \mathbf{U} \boldsymbol{\Sigma} \mathbf{V}^\dagger,
\end{equation}
where $\mathbf{U}$ contains the left singular vectors, $\boldsymbol{\Sigma}$ contains the singular values in descending order, and $\mathbf{V}$ contains the right singular vectors. 
The largest singular values and their associated modes represent the system's dominant dynamics.
A reduced basis is formed by retaining only the $r$ leading singular vectors, i.e., dominant modes:
\begin{equation}
    \mathbf{Q} \approx \mathbf{U}_r \boldsymbol{\Sigma}_r \mathbf{V}_r^\dagger,
\end{equation}
where $\mathbf{U}_r$, $\boldsymbol{\Sigma}_r$, and $\mathbf{V}_r$ contain the first $r$ singular vectors and values.
The full-order state is then approximated as:
\begin{equation}
    \mathbf{q}(t_k) \approx \mathbf{U}_r \, \mathbf{q}_r(t_k),
    \label{eq:reduced_to_full}
\end{equation}
where $\mathbf{q}_r(t_k)$ is the reduced-coordinate representation.

Substituting \eqref{eq:reduced_to_full} into \eqref{eq:state_form_dgtd} and premultiplying by $\mathbf{U}_r^\dagger$ yields the Galerkin-projected reduced-order model:
\begin{equation}
    d_t \, \mathbf{q}_r(t) = \mathcal{A}_r \, \mathbf{q}_r(t) + \mathcal{B}_r\,\mathbf{u}(\vec{r}, t),
    \label{eq:rom_galerkin}
\end{equation}
where $\mathcal{A}_r = \mathbf{U}_r^\dagger \mathcal{A}\, \mathbf{U}_r$ and $\mathcal{B}_r = \mathbf{U}_r^\dagger \mathcal{B}$ are the projected system matrices.
This reduced system is integrated using the same explicit time-integration scheme as the full-order model to ensure consistency. Note that $r \ll N$.
Once the reduced operators have been constructed, the time evolution is performed entirely in the reduced space. The full-order states are reconstructed from the reduced solution only during RCS post-processing.

\subsection{Multi-Incidence Training Strategy}\label{sec:multi-incidence}
A key aspect of snapshot-based MOR is ensuring that the snapshot ensemble spans the range of the system behaviors of interest. 
For radar cross section (RCS) analysis, the reduced basis must capture the system's response across all relevant incidence angles.
Since POD relies entirely on the snapshots available in the training data, a basis constructed from a single incidence direction typically fails to generalize to other directions.

Multi-incidence training data are collected by exciting planewaves sequentially in a single full-order run.
Each pulse is delayed until the scattered response from the preceding incidence has been absorbed, so the resulting snapshots capture the responses to the different incidences in turn.
The forcing term $\mathbf{u}(\vec{r},t)$ concatenates these delayed excitations.
This avoids separate full-order runs for each incidence, at the cost of a longer simulation to accommodate the successive excitations and their decay.

The number of incidence angles required to adequately represent the system is governed by electromagnetic sampling theory \cite{Lee2023, Nilsson2005, Pan2014}. 
For a target enclosed by a cube of side $D$, the angular sampling resolution must satisfy
\begin{equation}
    \Delta\varphi, \Delta\theta \leq \frac{\pi}{k_0 D + 1.8\,(d_0)^{2/3}(k_0 D)^{1/3}},
    \label{eq:angular_step}
\end{equation}
where $d_0$ is the desired number of accuracy digits and $k_0$ is the free-space wavenumber. 
The total number of incidence vectors spanning azimuthal and elevation angles $[\varphi_{\mathrm{start}}, \varphi_{\mathrm{end}}] \times [\theta_{\mathrm{start}}, \theta_{\mathrm{end}}]$ is then
\begin{equation}
    M = \left( \left\lceil \frac{\varphi_{\mathrm{end}} - \varphi_{\mathrm{start}}}{\Delta\varphi} \right\rceil + 1 \right) \left( \left\lceil \frac{\theta_{\mathrm{end}} - \theta_{\mathrm{start}}}{\Delta\theta} \right\rceil + 1 \right).
    \label{eq:incident_vectors}
\end{equation}
Since the incidence direction is controlled by the source term $\mathbf{u}(\vec{r}, t)$, this criterion directly guides the selection of training incidence angles.
	\section{Results}
\label{sec:results}

This section validates the formulation in \autoref{sec:formulation} on two production RCS cases.
The full-order discretization follows \eqref{eq:state_form_dgtd}; training snapshots enter the POD basis as in \eqref{eq:snapshot_matrix}, and the reduced model is advanced according to \eqref{eq:rom_galerkin} (\autoref{sec:pod}).
Training-set design for multiple incidences follows \autoref{sec:multi-incidence}.

Full-order data and reference RCS come from the OpenSEMBA/dgtd Maxwell's equations full-wave solver developed by some of the authors and described in more detail in~\cite{MunozManterola2026DGTD}.
Unless noted, simulations use Gaussian planewaves injected through a TFSF excitation, Silver--M\"uller absorbing boundary conditions to terminate the domain, and PEC scatterer targets.
The solver exports the monolithic sparse operator \(\mathcal{A}\) of size \(N\times N\), with \(N=6\,n_{\mathrm{dofs}}\), and the training snapshots used below.
POD--Galerkin reduction and time marching of \(\mathbf{q}_r\) are performed in a separate central processing unit (CPU) post-process, with the same fourth-order explicit Runge--Kutta scheme as the full-order system.
As the two approaches employ different computational architectures, wall-clock times are not reported: the full-order run uses OpenSEMBA/dgtd, written in C++, and a graphics processing unit (GPU), while the reduced runs are implemented in Python and run on a CPU instead. Consequently, the results are not intended as a direct comparison of computational performance.
The figures of merit are \(n_{\mathrm{dofs}}\), \(N\), the reduced rank \(r\), the state-dimension reduction \(N/r\), and \(\mathrm{nnz}(\mathcal{A})\) against the dense reduced operator \(\mathcal{A}_r\).
The ratio \(N/r\) measures the reduction in state dimension, not the reduction in total memory.
RCS post-processing reconstructs \(\mathbf{q}\approx \mathbf{U}_r\mathbf{q}_r\) only when needed.

Unless noted, the reduced dimension is chosen by energy truncation,
\begin{equation}
	\min r:\quad
	\frac{\sum_{i=1}^{r}\sigma_i^{2}}{\sum_{i}\sigma_i^{2}}
	\ge \tau,
	\qquad
	\tau = 1-10^{-12}.
	\label{eq:pod-energy}
\end{equation}
The same \(\tau\) is used in both cases; \(r\) is \emph{not} prescribed, so different ranks at equal energy are part of the result.
Given the size of the snapshot matrices, the POD basis is computed using a randomized SVD rather than a full SVD; the energy criterion is applied to the resulting approximate singular values.

\subsection{Two-dimensional non-trivial PEC scatterer}
\label{sec:results-2d}

\begin{figure}[t]
	\centering
	\includegraphics[width=0.48\columnwidth]{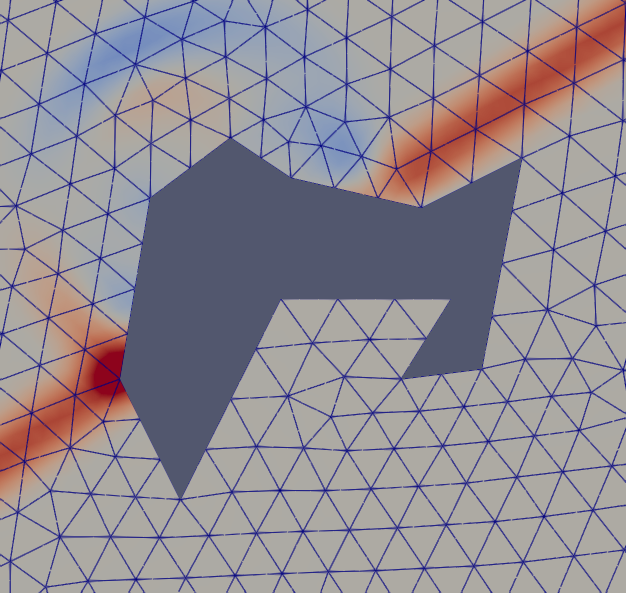}\hfill
	\includegraphics[width=0.48\columnwidth]{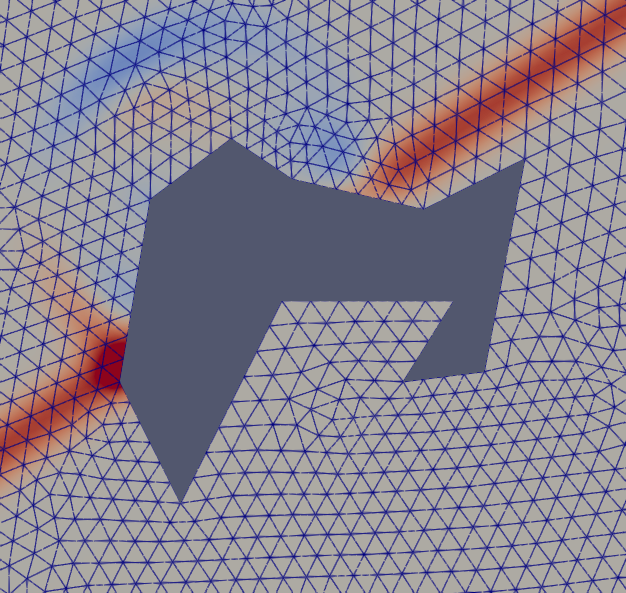}
	\caption{Two-dimensional non-trivial PEC scatterer.
	(a)~Baseline triangular mesh.
	(b)~The same mesh after one uniform refinement.
	Both panels show an \(E_x\) snapshot after the first training incidence, arriving from \(130^\circ\), and the resulting scatter.}
	\label{fig:geom-2d}
\end{figure}

The scatterer is a two-dimensional PEC object of non-trivial outline in vacuum: it is not a canonical shape, but was chosen for sharp angular features and a shallow cavity-like indentation on the side opposite the first training incidence.
The field basis is Gauss--Lobatto of order~3 on quadratic triangles.
The baseline mesh has \(5282\) elements; mean edge lengths range from \(\SI{0.17}{\metre}\) to \(\SI{0.69}{\metre}\), with an average of \(\SI{0.36}{\metre}\).
With \(n_{\mathrm{dofs}}=52820\) scalar DOFs per field component, the packed Maxwell state has size \(N=6\,n_{\mathrm{dofs}}=316920\).
On this mesh the full-order and reduced time step is \(\mathrm{d}t=\SI{3.336}{\pico\second}\) and the final time is \(T=\SI{200.14}{\nano\second}\).
One uniform refinement of the baseline mesh gives \(21128\) elements and a mean edge of \(\SI{0.18}{\metre}\), with \(n_{\mathrm{dofs}}=211280\) and \(N=1267680\), advanced at \(\mathrm{d}t=\SI{1.668}{\pico\second}\) to the same final time.
\autoref{fig:geom-2d} shows both discretizations and an \(E_x\) snapshot after the first training incidence has interacted with the scatterer.

Four Gaussian planewaves are included in a single full-order training run, excited sequentially as in \autoref{sec:multi-incidence}.
The evolution and RCS reference run uses a planewave arriving from \(120^\circ\) with respect to the \(+x\) axis, an incidence that was not used during training.
On the baseline mesh, every exported training state sample is retained for POD (\(n_s=2401\)), and the reduced system is advanced with the same time step.

Bistatic RCS is obtained by near-to-far-field (NTFF) transformation on a dedicated closed surface that is distinct from the TFSF box; the integration uses the exterior faces of that NTFF box.
The two-dimensional RCS \(\sigma_{\mathrm{2D}}\) has units of length and is reported as \(10\log_{10}(\sigma_{\mathrm{2D}}/\SI{1}{\metre})\), in dB relative to one metre.
The comparisons below are bistatic cuts at \(f=\SI{50}{\mega\hertz}\) and \(f=\SI{350}{\mega\hertz}\), with \(\theta=\pi/2\) and \(\phi\in[0,360]^\circ\), together with a monostatic sweep at the held-out angle up to \(\SI{400}{\mega\hertz}\).
The incident Gaussian pulse has its power spectrum at \(1/e\) at \(f\approx\SI{477}{\mega\hertz}\), so these frequencies lie within its band.
The scatterer is enclosed by a square of side \(D=\SI{2}{\metre}\), fixed by its \(\SI{2}{\metre}\) extent in \(x\) and its \(\SI{1.8}{\metre}\) extent in \(y\).
With \(\theta=\pi/2\), \eqref{eq:angular_step} sets the admissible azimuthal step.
For two accurate digits, \(d_0=2\), that step is at most \(31^\circ\) at \(\SI{50}{\mega\hertz}\) and \(8.3^\circ\) at \(\SI{350}{\mega\hertz}\).

On the baseline mesh the four training planewaves travel towards the centre of the scatterer and arrive from \(130^\circ\), \(125^\circ\), \(115^\circ\), and \(110^\circ\) with respect to the \(+x\) axis, in that order; the first of these (\(130^\circ\)) is the snapshot in \autoref{fig:geom-2d}.
Those incidences leave a \(10^\circ\) gap between \(125^\circ\) and \(115^\circ\), across the held-out \(120^\circ\) direction, inside the \(\SI{50}{\mega\hertz}\) bound and outside the \(\SI{350}{\mega\hertz}\) bound.
The halved offsets \(125^\circ\), \(122.5^\circ\), \(117.5^\circ\), and \(115^\circ\) bring the largest gap down to \(5^\circ\), inside the \(\SI{350}{\mega\hertz}\) limit, on the same baseline mesh and time step.
A uniform refinement of the baseline mesh, shown in \autoref{fig:geom-2d}(b), was also run at the held-out \(120^\circ\) incidence with the training angles unchanged.

\begin{figure*}[t]
	\centering
	\includegraphics[width=\textwidth]{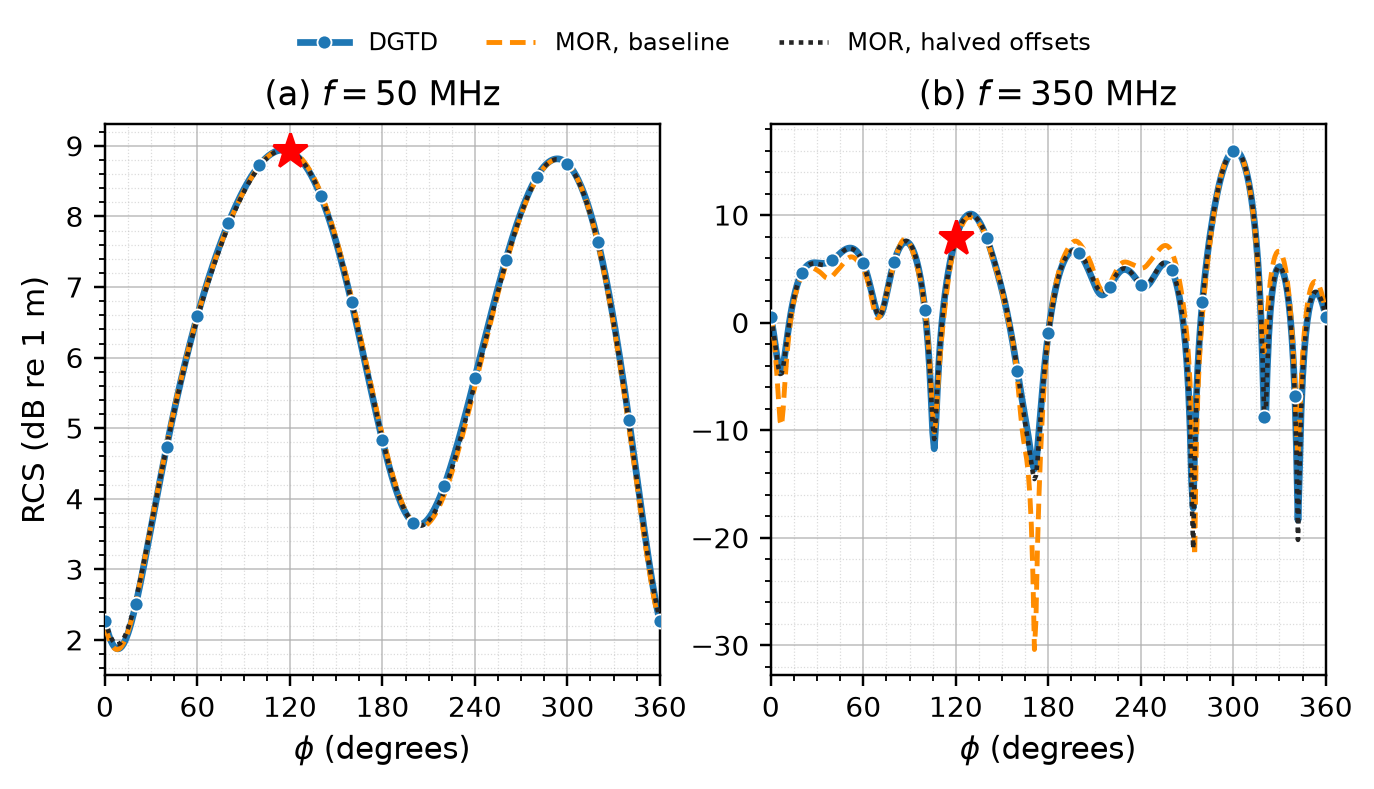}
	\caption{Two-dimensional bistatic RCS at the held-out \(120^\circ\) incidence: live DGTD, the baseline reduced model (training incidences \(130^\circ\), \(125^\circ\), \(115^\circ\), \(110^\circ\)), and the halved-offset reduced model (\(125^\circ\), \(122.5^\circ\), \(117.5^\circ\), \(115^\circ\)).
	(a)~\(f=\SI{50}{\mega\hertz}\).
	(b)~\(f=\SI{350}{\mega\hertz}\).
	Same POD energy threshold.
	The red star marks the monostatic direction.}
	\label{fig:rcs-2d}
\end{figure*}

\begin{figure}[t]
	\centering
	\includegraphics[width=\columnwidth]{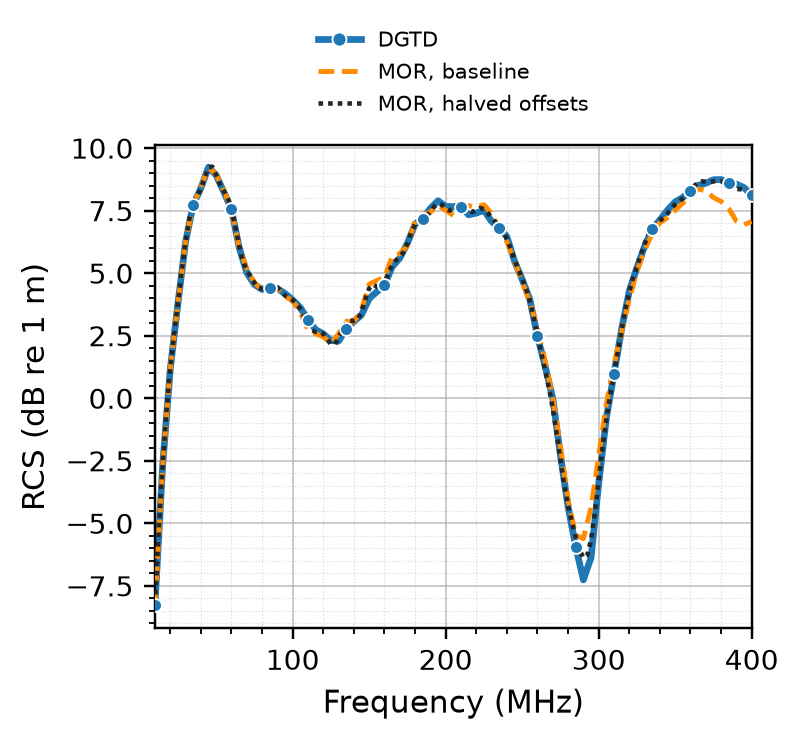}
	\caption{Two-dimensional monostatic RCS at the held-out incidence \(\phi=120^\circ\): live DGTD, the baseline reduced model (training incidences \(130^\circ\), \(125^\circ\), \(115^\circ\), \(110^\circ\)), and the halved-offset reduced model (\(125^\circ\), \(122.5^\circ\), \(117.5^\circ\), \(115^\circ\)).
	Same POD energy threshold.}
	\label{fig:rcs-2d-mono}
\end{figure}

Under the energy threshold~\eqref{eq:pod-energy}, \autoref{fig:rcs-2d} and \autoref{fig:rcs-2d-mono} compare the baseline and halved-offset reduced models with the live full-order DGTD simulation.
At \(f=\SI{50}{\mega\hertz}\) the bistatic curves overlap.
At \(f=\SI{350}{\mega\hertz}\), where the baseline gap exceeds the angular step, the baseline training separates from the full-order result in the deep nulls near \(171^\circ\), \(275^\circ\), \(321^\circ\), and \(342^\circ\).
Along the monostatic cut the baseline traces stay together until the null near \(\SI{290}{\mega\hertz}\) and separate again toward \(\SI{400}{\mega\hertz}\).
The halved-offset bistatic cuts overlap the full-order result at both frequencies, aside from a deeper null near \(274^\circ\) at \(\SI{350}{\mega\hertz}\), and the monostatic trace stays with it up to \(\SI{400}{\mega\hertz}\), with only a slightly shallower null.
The refined-mesh curves stay so close to this baseline comparison that they are omitted.

\autoref{tab:stats-2d} lists the full-order size and the reduced rank for the baseline mesh.
Training and evolution use that mesh; only the forcing changes.
The half-offset study uses the same mesh and time step.
The refined-mesh study is not given a second rank.

\begin{table}[t]
	\centering
	\caption{Two-dimensional non-trivial PEC scatterer: degrees of freedom and reduced rank for multi-incidence training and single-incidence evolution.}
	\label{tab:stats-2d}
	\begin{tabular}{lc}
		\toprule
		Quantity & Value \\
		\midrule
		\multicolumn{2}{l}{\emph{Full-order model}} \\
		Mesh elements & \(5282\) \\
		Element mean edge \(h_{\min}/h_{\mathrm{avg}}/h_{\max}\) & \(\SI{0.17}{\metre}/\SI{0.36}{\metre}/\SI{0.69}{\metre}\) \\
		\(n_{\mathrm{dofs}}\) & \(52820\) \\
		\(N=6 n_{\mathrm{dofs}}\) & \(316920\) \\
		\(\mathrm{nnz}(\mathcal{A})\) & \(19908604\) \\
		Training snapshots \(n_s\) & \(2401\) \\
		\midrule
		\multicolumn{2}{l}{\emph{Reduced model}} \\
		Reduced rank \(r\) & \(727\) \\
		State-dimension reduction \(N/r\) & \(\approx 436\) \\
		\(\mathcal{A}_r\) & \(727\times 727\) \\
		\bottomrule
	\end{tabular}
\end{table}

The discrepancy between each reduced RCS and the live full-order DGTD result is the relative discrete \(L^2\) error on the linear RCS,
\begin{equation}
	e_{L^2}
	=
	\frac{
		\lVert \mathrm{RCS}_{\mathrm{MOR}} - \mathrm{RCS}_{\mathrm{DGTD}} \rVert_2
	}{
		\lVert \mathrm{RCS}_{\mathrm{DGTD}} \rVert_2
	}.
	\label{eq:rcs-l2}
\end{equation}
\autoref{tab:rcs-2d-l2} collects \eqref{eq:rcs-l2} for the baseline mesh, the uniformly refined mesh, and the halved training offsets.
The bistatic columns are the cuts at \(f=\SI{50}{\mega\hertz}\) and \(f=\SI{350}{\mega\hertz}\), with \(\phi\in[0,360]^\circ\).
The monostatic column is the held-out cut at \(120^\circ\), from \(\SI{10}{\mega\hertz}\) to \(\SI{400}{\mega\hertz}\).
The halved-offset model has low normalized errors in all three comparisons: \(0.00624\) and \(0.00910\) for the bistatic cuts, and \(0.0212\) over the monostatic sweep (about \(0.62\%\), \(0.91\%\), and \(2.12\%\), respectively).
This demonstrates close agreement with the full-order result both at the two bistatic frequencies and across the monostatic frequency range.
Halving the training offsets lowers the \(\SI{350}{\mega\hertz}\) bistatic error from \(0.0762\) to \(0.00910\) and the monostatic error from \(0.109\) to \(0.0212\), whereas uniform mesh refinement alone leaves the errors close to the baseline.
This contrast indicates that the improvement comes from better angular sampling rather than mesh refinement: the baseline gap of \(10^\circ\) exceeds the step allowed at \(\SI{350}{\mega\hertz}\), leaving the training snapshots without the angular information needed at that frequency.

\begin{table}[t]
	\centering
	\caption{\(L^2\) error of the reduced RCS compared against the full-order DGTD case.}
	\label{tab:rcs-2d-l2}
	\begin{tabular}{lccc}
		\toprule
		& \multicolumn{2}{c}{Bistatic} & \\
		\cmidrule(lr){2-3}
		Study & \SI{50}{\mega\hertz} & \SI{350}{\mega\hertz} & Monostatic \\
		\midrule
		Baseline mesh & \(0.0100\) & \(0.0762\) & \(0.109\) \\
		One uniform refinement & \(0.0101\) & \(0.0718\) & \(0.107\) \\
		Halved training offsets & \(0.00624\) & \(0.00910\) & \(0.0212\) \\
		\bottomrule
	\end{tabular}
\end{table}

\subsection{Three-dimensional NASA almond}
\label{sec:results-3d}

The scatterer is a NASA almond of characteristic size \(\SI{25}{\centi\metre}\), on a second-order curvilinear tetrahedron mesh designed around \(\SI{5}{\giga\hertz}\), in vacuum with a PEC body and Silver--M\"uller outer boundary.
The field basis is Legendre--Gauss--Lobatto of order~2.
At the comparison frequencies of \(\SI{1}{\giga\hertz}\) and \(\SI{3}{\giga\hertz}\), the mesh provides finer spatial sampling relative to the wavelength.
The mesh has \(93653\) elements; mean edge lengths range from \(\SI{7.9}{\milli\metre}\) to \(\SI{27}{\milli\metre}\), with an average of \(\SI{18}{\milli\metre}\).
The almond is enclosed by a cube of side \(D=\SI{25.2}{\centi\metre}\), fixed by its length; the cross-section is \(\SI{9.76}{\centi\metre}\) by \(\SI{3.25}{\centi\metre}\).

The training full-order run uses eight TFSF planewaves in one simulation, excited sequentially as in the two-dimensional case, with \(\mathrm{d}t=\SI{1.668}{\pico\second}\), \(T=\SI{53.37}{\nano\second}\), and \(1601\) exported state samples.
POD retains every fourth of those samples (\(n_s=401\)), because the full set does not fit in memory.
This stride does not change the truncation criterion~\eqref{eq:pod-energy}.

All incidences enter through the tip of the almond and travel towards its centre.
The eight training planewaves deviate from the almond axis by \(\pm1.25^\circ\) and \(\pm2.5^\circ\) in both the \(xz\) and \(xy\) planes, rather than following a full angular sweep per \eqref{eq:angular_step}--\eqref{eq:incident_vectors}.
They are launched in the following order: \(1.25^\circ\) in the \(xz\) plane, \(1.25^\circ\) to one side in the \(xy\) plane, \(1.25^\circ\) to the other side in the \(xy\) plane, \(-1.25^\circ\) in the \(xz\) plane, and then the same sequence at \(2.5^\circ\).
Although the training incidences do not form a complete angular grid, they sample deviations from the almond axis in both principal planes. 

The evolution and RCS reference run uses a single planewave with electric-field polarization $\hat{\mathbf p}=(0,0,1)$ and the same pulse as in training, arriving along the almond axis at \(0^\circ\) in both the \(xz\) and \(xy\) planes, an incidence that was not used during training.
In this run, as in the training set, \(\mathbf{H}\) is the field fixed by the propagation vector inferred from the incidence angle.
The reduced system is advanced with the same time step.

As in the two-dimensional case, bistatic RCS is obtained by a near-to-far-field transformation.
Bistatic comparisons are shown at \(1\) and \(\SI{3}{\giga\hertz}\), with \(\theta=\pi/2\), together with the monostatic response at the nose.
The incident Gaussian pulse has its power spectrum at \(1/e\) at \(f\approx\SI{1.75}{\giga\hertz}\).
\eqref{eq:angular_step} sets one admissible step for both \(\Delta\varphi\) and \(\Delta\theta\).
For two accurate digits, \(d_0=2\), that step is at most \(17.5^\circ\) at \(\SI{1}{\giga\hertz}\) and \(7.8^\circ\) at \(\SI{3}{\giga\hertz}\).
Tilts in the \(xy\) plane are the \(\varphi\) samples and tilts in the \(xz\) plane are the \(\theta\) samples.
Each angle leaves a \(2.5^\circ\) gap across the held-out nose, inside both bounds.

\begin{figure}[t]
	\centering
	\includegraphics[width=\columnwidth]{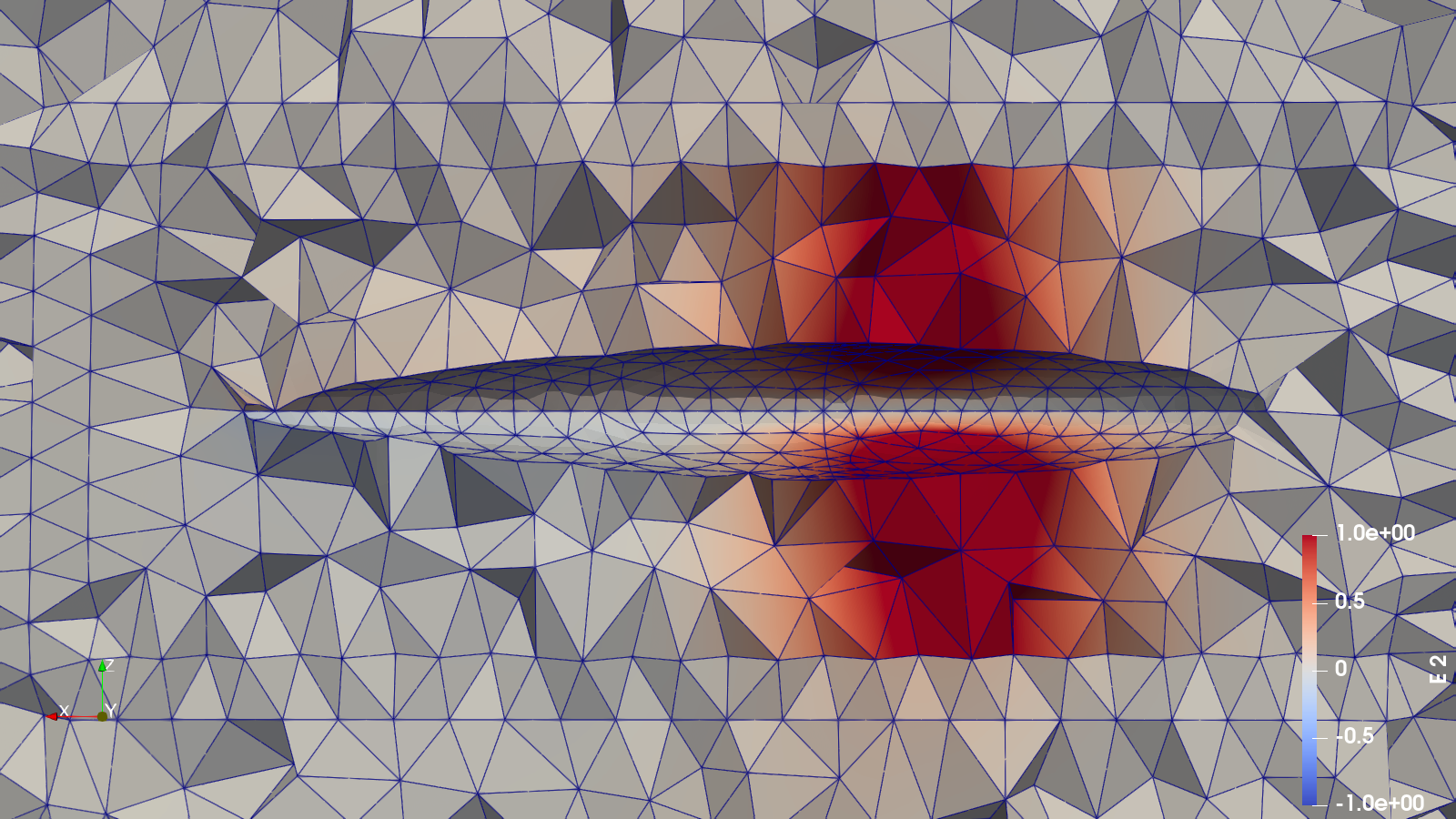}
	\caption{NASA almond on a cut of the tetrahedral mesh through the \(xz\) plane at \(y=0\): \(E_z\) snapshot of the planewave arriving along the almond axis at \(0^\circ\).
	Training incidences lie at \(\pm1.25^\circ\) and \(\pm2.5^\circ\) from that axis.
	Scattered contributions are faint at this color scale relative to the incident field.}
	\label{fig:geom-3d}
\end{figure}

\autoref{fig:geom-3d} shows a cut of the three-dimensional tetrahedral mesh in the \(xz\) plane at \(y=0\), together with an \(E_z\) snapshot of the planewave arriving along the almond axis at \(0^\circ\).
The training incidences lie at \(\pm1.25^\circ\) and \(\pm2.5^\circ\) from that axis, in the \(xz\) and \(xy\) planes.
At the plotted color scale the scattered field is only weakly visible compared with the incident pulse.

\begin{figure*}[t]
	\centering
	\includegraphics[width=\textwidth]{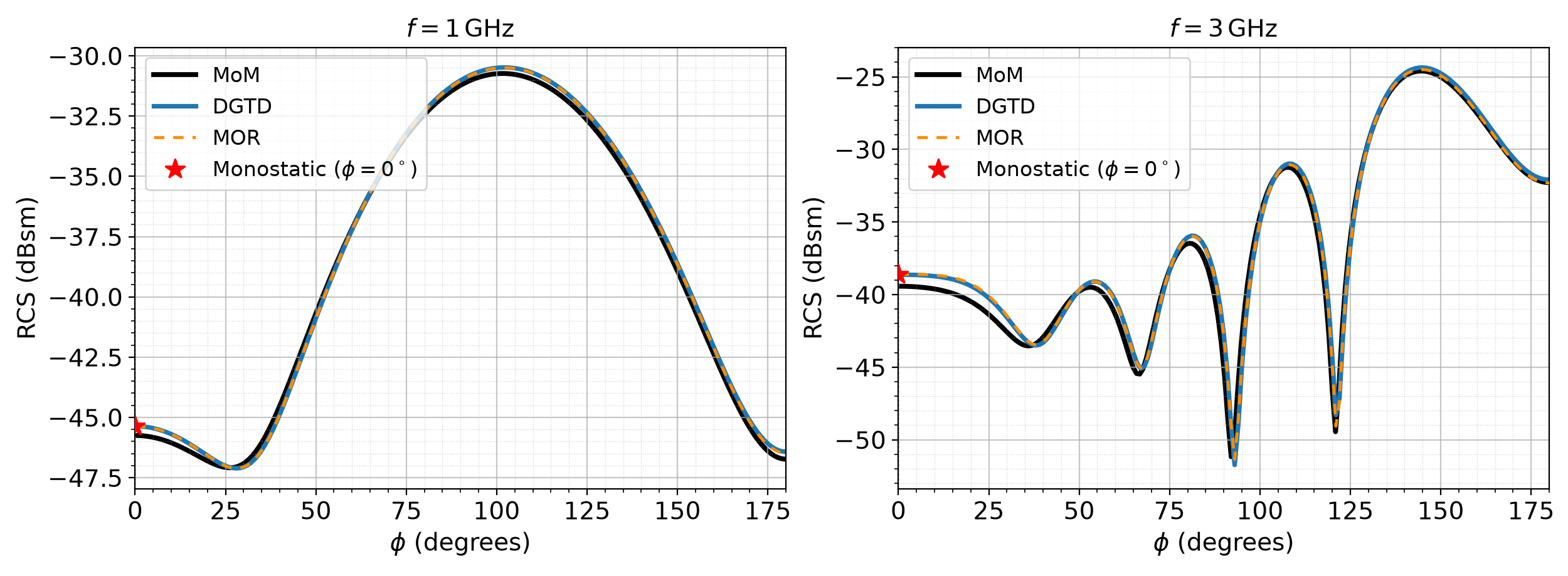}
	\caption{Three-dimensional bistatic RCS on \(\phi\in[0,180]^\circ\): DGTD, MOR, and MoM at \(1\,\mathrm{GHz}\) (left) and \(\SI{3}{\giga\hertz}\) (right).
	The red star marks the monostatic look direction \(\phi=0^\circ\).}
	\label{fig:rcs-3d}
\end{figure*}

\autoref{fig:rcs-3d} overlays bistatic RCS for DGTD, MOR, and an independent method-of-moments (MoM) open source reference \cite{PUMA-EM} on \(\phi\in[0,180]^\circ\).
The RCS values are expressed in decibels relative to a square metre (dBsm); the absolute deviations below are in dB on that half-cut, after interpolating each pair onto a common \(\phi\) grid.

At \(f=\SI{1}{\giga\hertz}\), DGTD and MOR agree to plotting precision: mean absolute deviation \(0.014\,\mathrm{dB}\), root-mean-square error (RMSE) \(0.019\,\mathrm{dB}\), and peak absolute deviation \(0.061\,\mathrm{dB}\).
Against MoM the residual is small and nearly flat: peak absolute deviation \(0.39\,\mathrm{dB}\) at the forward tip \(\phi=0^\circ\), mean absolute deviation \(0.38\,\mathrm{dB}\) within \(\pm 10^\circ\) of the tip, and \(0.23\,\mathrm{dB}\) outside \(\pm 20^\circ\).

At \(f=\SI{3}{\giga\hertz}\), DGTD and MOR remain close (mean absolute deviation \(0.11\,\mathrm{dB}\), RMSE \(0.14\,\mathrm{dB}\), peak \(0.77\,\mathrm{dB}\)), so the reduced model still tracks the exported full-order solver.
Relative to MoM, the forward tip again shows an amplitude offset: mean absolute deviation \(0.82\,\mathrm{dB}\) and peak \(0.86\,\mathrm{dB}\) within \(\pm 10^\circ\) of \(\phi=0^\circ\).

The larger pointwise peaks, a few dB near \(\phi\approx 90^\circ\)--\(120^\circ\), sit on the deep bistatic nulls in \autoref{fig:rcs-3d}.
The DGTD/MOR and MoM nulls share the same pattern but are offset by about \(1^\circ\) in \(\phi\) (MoM near \(92^\circ\), DGTD near \(93^\circ\)).
The largest sample-wise errors lie on the steep flanks, where \(|\partial\mathrm{RCS}/\partial\phi|\) is largest (correlation \(0.58\) between absolute error and local slope).
A best-fit shift of \(+0.6^\circ\) lowers the half-cut RMSE from \(0.81\,\mathrm{dB}\) to \(0.54\,\mathrm{dB}\) and the peak absolute deviation from \(2.94\,\mathrm{dB}\) to \(1.32\,\mathrm{dB}\).
Those spikes are a small pattern shift at sharp nulls.

MOR follows DGTD through both the tip offset and the null region, so the MoM residual belongs to the full-order solution.
The tip offset is consistent with under-resolved elements on the almond nose, and a companion run on a slightly finer mesh reduces it.
The production mesh is kept as the MOR benchmark: it is the operator and snapshot source of the reduction study, and the DGTD--MOR metrics above are the fidelity of the reduced model to that full-order run.

\begin{figure}[t]
	\centering
	\includegraphics[width=\columnwidth]{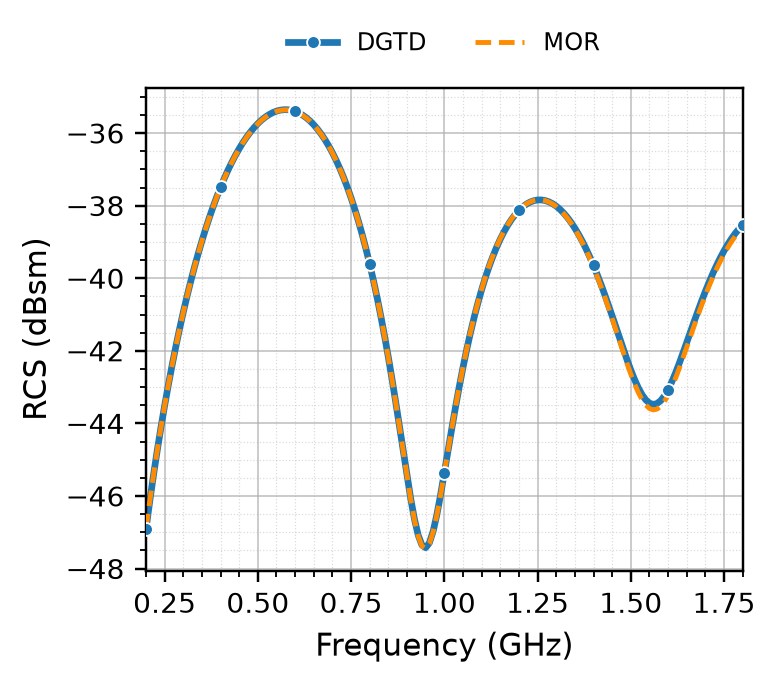}
	\caption{Three-dimensional monostatic RCS at the held-out nose-on incidence \(\phi=0^\circ\), \(\theta=\pi/2\): live DGTD and the reduced model.
	Same POD energy threshold.}
	\label{fig:rcs-3d-mono}
\end{figure}

\autoref{fig:rcs-3d-mono} is the monostatic RCS at that same held-out nose, \(\theta=\pi/2\) and \(\phi=0^\circ\).
The plotted band runs from \(\SI{0.2}{\giga\hertz}\) to \(\SI{1.8}{\giga\hertz}\), reaching the \(1/e\) frequency of the incident pulse.
The reduced trace stays with the full-order result; the largest separation on this cut is \(0.15\,\mathrm{dB}\) near \(\SI{1.6}{\giga\hertz}\).
The bistatic and monostatic comparisons show the same outcome: the reduced model reproduces the full-order DGTD response at the held-out nose.
The training gaps of \(2.5^\circ\) lie inside \eqref{eq:angular_step} at both comparison frequencies.
Where DGTD and MOR both depart from MoM, they do so together.
The forward-tip offset is a limit of the full-order mesh: a finer mesh at the nose reduces it.

\autoref{tab:stats-3d} lists the full-order size and the reduced rank for this mesh.
Training and evolution differ only in the forcing.

\begin{table}[t]
	\centering
	\caption{Three-dimensional NASA almond: degrees of freedom and reduced rank for eight-wave training and single-incidence evolution.}
	\label{tab:stats-3d}
	\begin{tabular}{lc}
		\toprule
		Quantity & Value \\
		\midrule
		\multicolumn{2}{l}{\emph{Full-order model}} \\
		Mesh elements & \(93653\) \\
		Element mean edge \(h_{\min}/h_{\mathrm{avg}}/h_{\max}\) & \(\SI{7.9}{\milli\metre}/\SI{18}{\milli\metre}/\SI{27}{\milli\metre}\) \\
		\(n_{\mathrm{dofs}}\) & \(936530\) \\
		\(N=6 n_{\mathrm{dofs}}\) & \(5619180\) \\
		\(\mathrm{nnz}(\mathcal{A})\) & \(864512170\) \\
		Training snapshots \(n_s\) & \(401\) \\
		\midrule
		\multicolumn{2}{l}{\emph{Reduced model}} \\
		Reduced rank \(r\) & \(246\) \\
		State-dimension reduction \(N/r\) & \(\approx 2.28\times 10^{4}\) \\
		\(\mathcal{A}_r\) & \(246\times 246\) \\
		\bottomrule
	\end{tabular}
\end{table}

	\section{Conclusions}\label{sec:conclusions}
We presented a production workflow for snapshot-based MOR of DGTD Maxwell scattering, designed to reproduce the transient response and RCS at incidence angles not used to train the reduced model.
Starting from the global sparse evolution operator exported by OpenSEMBA/dgtd, the workflow builds a POD basis from sequential multi-incidence training trajectories and uses Galerkin projection to form the reduced system. The reduced state is advanced with the same time step as the full-order model, and the full-order state is reconstructed only for RCS post-processing.

Across the two benchmarks, the state dimension is reduced by factors of about \(436\) and \(2.3\times 10^{4}\), while retaining close agreement with the full-order DGTD results.
For the two-dimensional case, with denser angular training, the relative \(L^2\) RCS error is below \(0.022\) across the bistatic cuts and monostatic sweep, demonstrating accurate predictions at held-out incidence angles.
For the NASA almond three-dimensional case, DGTD and MOR agree closely, with mean absolute deviations of \(0.014\,\mathrm{dB}\) at \(\SI{1}{\giga\hertz}\) and \(0.11\,\mathrm{dB}\) at \(\SI{3}{\giga\hertz}\); MOR also tracks the DGTD monostatic response.
Where the results differ from the method-of-moments reference, DGTD and MOR show the same deviations, indicating that these discrepancies arise from the full-order solution rather than the reduction.

Embedding the MOR evolution into the OpenSEMBA/dgtd suite so that reduced-order time marching shares the same optimized computational stack as the full-order solver is left as future work; only then would wall-clock comparisons within a single suite become meaningful.

	\section{Acknowledgements}
	This work was supported by the European Union's EU Framework Programme for Research and Innovation Horizon Europe under Grant Agreement No.~101168880 (Project website: \url{https://dn-isense.eu/}), by ESAMA under Grant PID2022-137495OB-C31, financed by MICIU/AEI/10.13039/501100011033 and by ERDF, EU, and by Grant PRE2020-093407, financed by MICIU/AEI/10.13039/501100011033 and ‘FSE invierte en tu futuro’, and by Plasma reconfigUrabLe metaSurface tEchnologies (PULSE), funded by the European Innovation Council under the EIC Pathfinder Open 2022 program (protocol number 101099313).

	Funded by the European Union. Views and opinions expressed are however those of the author(s) only and do not necessarily reflect those of the European Union. 
	The European Union can not be held responsible for them. 

	Disclosure of artificial intelligence (AI) use: The authors used Cursor Grok 4.6 for formatting, spellchecking, and ensuring mathematical expression coherence throughout this paper.

	\bibliographystyle{IEEEtran}
	\bibliography{references.bib}

	\clearpage
\makeatletter
\def\@IEEEBIOskipN{3.5\baselineskip}
\def\@IEEEBIOhangwidth{1.10in}
\renewenvironment{IEEEbiography}[2][]{%
\normalfont\@IEEEcompsoconly{\sffamily}\footnotesize%
\unitlength 1in\parskip=0pt\par\parindent 1em\interlinepenalty500%
\@IEEEtrantmpdimenA=\@IEEEBIOhangdepth%
\advance\@IEEEtrantmpdimenA by \@IEEEBIOskipN%
\advance\@IEEEtrantmpdimenA by 1\baselineskip%
\@IEEEtranneedspace{\@IEEEtrantmpdimenA}{\relax}%
\vskip\@IEEEBIOskipN minus 0\baselineskip%
\def\@IEEEtempbiographybox{{\setlength{\fboxsep}{0pt}\framebox{%
\begin{minipage}[b][\@IEEEBIOphotodepth][c]{\@IEEEBIOphotowidth}\centering PLACE\\ PHOTO\\ HERE \end{minipage}}}}%
\@ifmtarg{#1}{\relax}{\def\@IEEEtempbiographybox{\mbox{\begin{minipage}[b][\@IEEEBIOphotodepth][c]{\@IEEEBIOphotowidth}%
\centering%
#1%
\end{minipage}}}}%
\if@IEEEbiographyTOCentrynotmade%
\setcounter{IEEEbiography}{-1}%
\refstepcounter{IEEEbiography}%
\addcontentsline{toc}{section}{Biographies}%
\global\@IEEEbiographyTOCentrynotmadefalse%
\fi%
\refstepcounter{IEEEbiography}%
\addcontentsline{toc}{subsection}{#2}%
\let\@IEEEBIOORGparCMD=\par%
\edef\par{\hfil\break\indent}%
\settoheight{\@IEEEtrantmpdimenA}{\@IEEEtempbiographybox}%
\@IEEEtrantmpdimenB=\@IEEEBIOhangdepth%
\@IEEEtrantmpcountA=\@IEEEtrantmpdimenB%
\divide\@IEEEtrantmpcountA by \baselineskip%
\advance\@IEEEtrantmpcountA by 1%
\hangindent\@IEEEBIOhangwidth%
\hangafter-\@IEEEtrantmpcountA%
\settoheight{\@IEEEtrantmpdimenB}{\mbox{T}}%
\noindent\makebox[0pt][l]{\hspace{-\@IEEEBIOhangwidth}\raisebox{\@IEEEtrantmpdimenB}[0pt][0pt]{%
\raisebox{-\@IEEEBIOphotodepth}[0pt][0pt]{\@IEEEtempbiographybox}}}%
\noindent\textbf{#2\ }\@IEEEgobbleleadPARNLSP}{\relax\let\par=\@IEEEBIOORGparCMD\par%
\par\normalfont}%
\makeatother

\newcommand{\biographyphoto}[1]{%
  \includegraphics[width=1in,height=1.25in,clip,keepaspectratio]{#1}%
}

\begin{IEEEbiography}[\biographyphoto{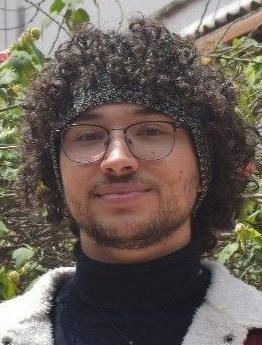}]{Carlos J. Ramos-Salas}
  was born in Venezuela in 2000.
  He received the B.Sc. degree in Physics in 2022 and the B.Sc. degree in Mathematics in 2024 from the National University of Colombia.
  In 2024, he obtained the M.Sc. degree in Physics and Mathematics from the University of Granada through a scholarship from the Fundación Carolina.
  
  He is currently pursuing the Ph.D. degree at the University of Granada as part of the iSense Doctoral Network project under a Marie Skłodowska-Curie Doctoral Fellowship, where he works on simulation methods for electromagnetic interference and electromagnetic compatibility phenomena.
  His research interests include computational electromagnetics, system identification, reduced-order modeling, numerical analysis, and functional analysis.
\end{IEEEbiography}

\begin{IEEEbiography}[\biographyphoto{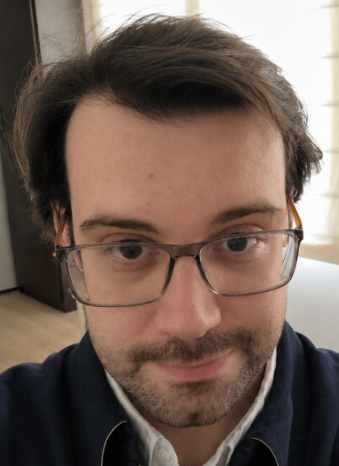}]{Alejandro Mu\~noz Manterola}
received the M.Sc. degree in material science from the University of Oviedo, Oviedo, Spain, in 2019.
He received the Ph.D. degree in computational electromagnetics from the University of Granada, Granada, Spain.

He has been granted a Formaci\'on de Personal Investigador (FPI) scholarship.
He is a Researcher with the Department of Electromagnetism and Matter Physics, University of Granada.
His current research includes computational electromagnetics, electromagnetic compatibility, and material analysis.
\end{IEEEbiography}

\begin{IEEEbiography}[\biographyphoto{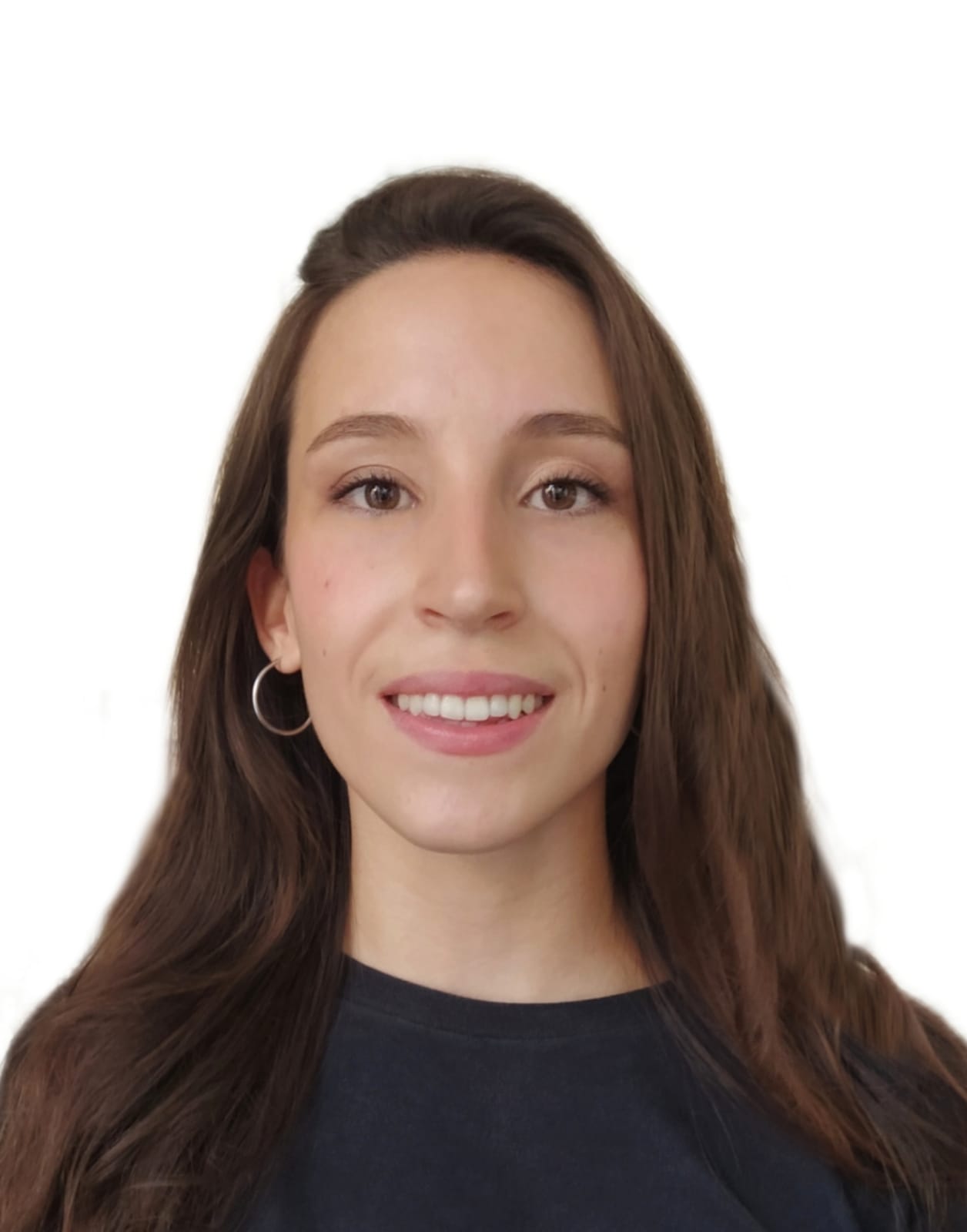}]{Noelia Naranjo}
  received her Bachelor degree in Electrical Engineering at Universidad Polit\'{e}cnica de Madrid (UPM), Spain, in 2025, and is currently pursuing her Master's degree in the same field at UPM. Her research interests include model-order reduction techniques for computational electromagnetics.
\end{IEEEbiography}

\newpage

\begin{IEEEbiography}[\biographyphoto{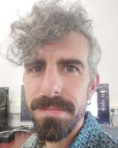}]{Alberto Gasc\'on Bravo}
  received the M.Sc. and Ph.D. degrees in physics from the University of Granada, Granada, Spain, in 2009 and 2014, respectively.
  
  He is currently a Postdoctoral Researcher with the Department of Electromagnetism and Matter Physics, the University of Granada.
  He has worked in the fields of astroparticle physics and accelerator physics.
  His current research interests include electromagnetic compatibility, computational electromagnetism, and material analysis.
\end{IEEEbiography}

\begin{IEEEbiography}[\biographyphoto{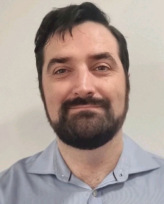}]{Luis D\'iaz Angulo}
received the M.Sc. and Ph.D. degrees in physics and the M.Sc. degree in electronics engineering from the University of Granada, Granada, Spain, in 2008, 2014, and 2015, respectively.

He is currently an Associate Professor with the Department of Electromagnetism and State Matter, University of Granada.
He has worked in time domain computational electromagnetics, especially discontinuous galerkin and finite-differences.
The main applications of these methods have been in the areas of electromagnetic compatibility, and material characterization.
\end{IEEEbiography}

\begin{IEEEbiography}[\biographyphoto{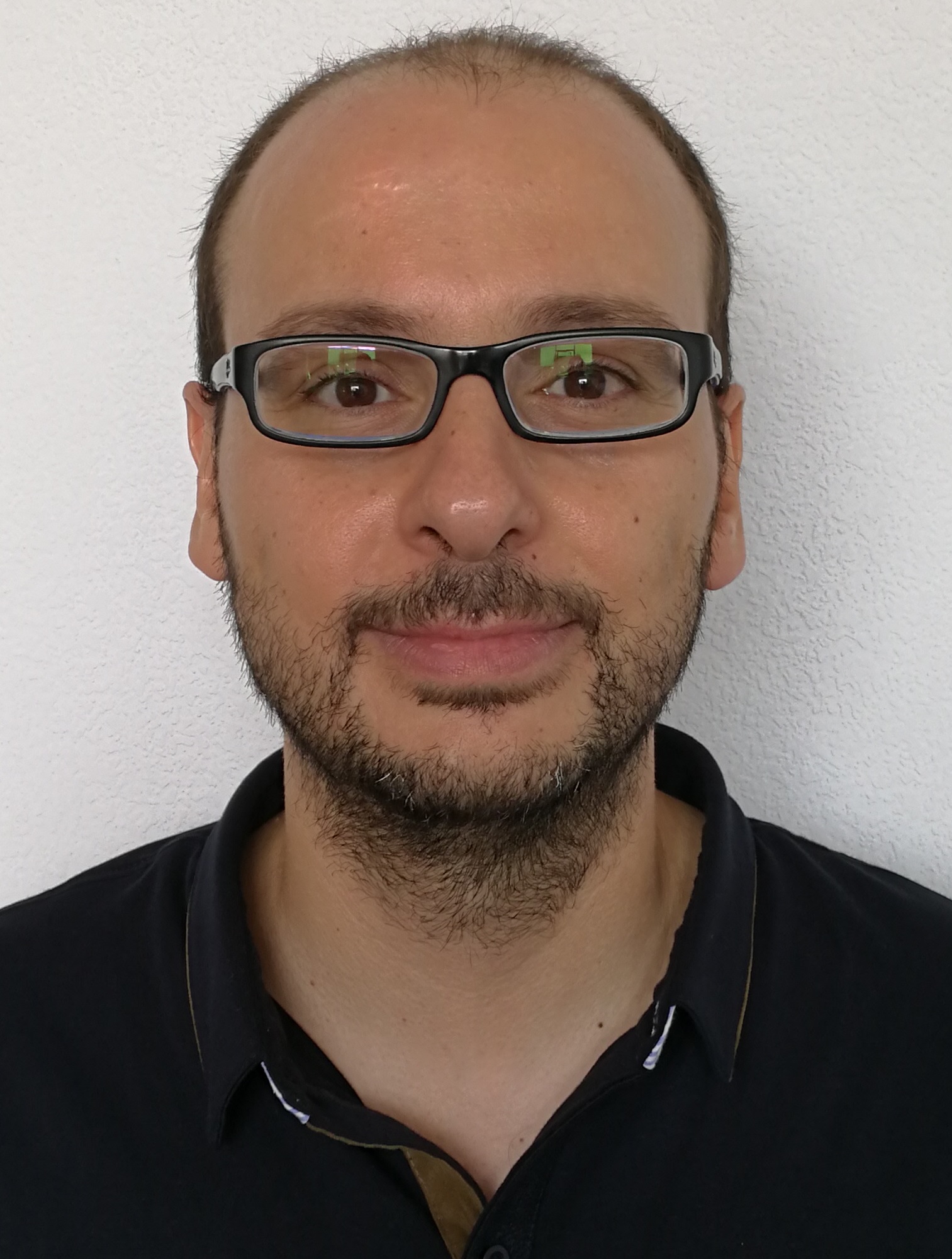}]{Valent\'in de la Rubia}
  received the Ingeniero de Telecomunicaci\'{o}n and Ph.D. degrees from the Universidad Polit\'{e}cnica de Madrid (UPM), Madrid, Spain, in 2003 and 2008, respectively.

  He has been an Assistant Professor with UPM since 2011. His current research interests include computational electromagnetics and model-order reduction techniques, such as reduced-basis methods, for fast and reliable electromagnetic (EM) analysis, with emphasis on the development of EM-based computer-aided design tools.
\end{IEEEbiography}

\end{document}